\documentclass[conference, a4paper]{IEEEtran}
\IEEEoverridecommandlockouts
\usepackage{hyperref}

\usepackage{cite}
\usepackage{amsmath,amssymb,amsfonts}
\usepackage{algorithmic}
\usepackage{graphicx}
\usepackage{textcomp}
\usepackage{multirow}
\usepackage{hhline}

\usepackage{xcolor}
\def\BibTeX{{\rm B\kern-.05em{\sc i\kern-.025em b}\kern-.08em
    T\kern-.1667em\lower.7ex\hbox{E}\kern-.125emX}}
\begin{document}

\title{NICER: Neural Image Codecs with Randomness for Perceptual Quality Adaptation\\
}

\author{
Huu-Tai Phung$^{1}$,
Chun-Hung Wu$^{1}$,
Yen-Kuan Ho$^{1}$,
Yu-Hsiang Lin$^{1}$,
Tzu-Hsiang Chou$^{1}$,\\
Leandro Weber Tavares$^{2}$,
Guilherme Ribeiro Corrêa$^{2}$,
Wen-Hsiao Peng$^{1}$,\\
$^{1}$National Yang Ming Chiao Tung University, Taiwan \\
$^{2}$Federal University of Pelotas, Brazil
}


\maketitle

\begin{abstract}
Neural image codecs often produce blurry reconstructions at low bit rates. While perceptual codecs and quality enhancement methods improve perceptual quality, they often require complex adversarial training or incur excessive decoding overhead. To address these limitations, we propose NICER, which introduces randomness on the decoder side to steer existing neural image decoders towards perceptually realistic reconstructions without retraining the entire codec. NICER employs Noise Transform modules that inject random noise during decoding to enhance the realism of decoded images. NICER is optimized using Wasserstein Distortion, which aligns local statistics between the input and reconstructed images. This allows reconstructed textures to deviate from the exact ground truth while remaining perceptually plausible. Extensive experiments show that NICER significantly improves the perceptual quality of decoded images across multiple metrics, including LPIPS, DISTS, and NIQE. 

\end{abstract}


\section{Introduction}
\label{sec:intro}


Incorporating randomness into neural image codecs (NICs) has been shown to improve perceptual quality under the rate-distortion-perception trade-off~\cite{optimalcompress,universalrdp}. Yet, its application to modern variational autoencoder-based (VAE-based) codecs with hyperpriors remains insufficiently explored. In NICs, randomness is typically introduced as noise, such as uniform noise~\cite{optimalcompress}, to synthesize high-frequency details that are often missing in reconstructed images. At low bit rates, NICs tend to produce over-smoothed reconstructions~\cite{ftic}, a consequence of deterministic decoding and training objectives such as Mean-Squared Error (MSE) or Multi-Scale Structure Similarity (MS-SSIM)~\cite{ftic}, which may not fully align with human perception. These objectives bias the model towards predicting the conditional mean of possible reconstructions. While this reduces pixel-wise error, it suppresses fine textures and high-frequency details. This connection motivates the use of randomness to compensate for high-frequency details in modern NICs.

\begin{figure}[t!]
    \begin{center}
        \centering
        \includegraphics[width=.9\linewidth]{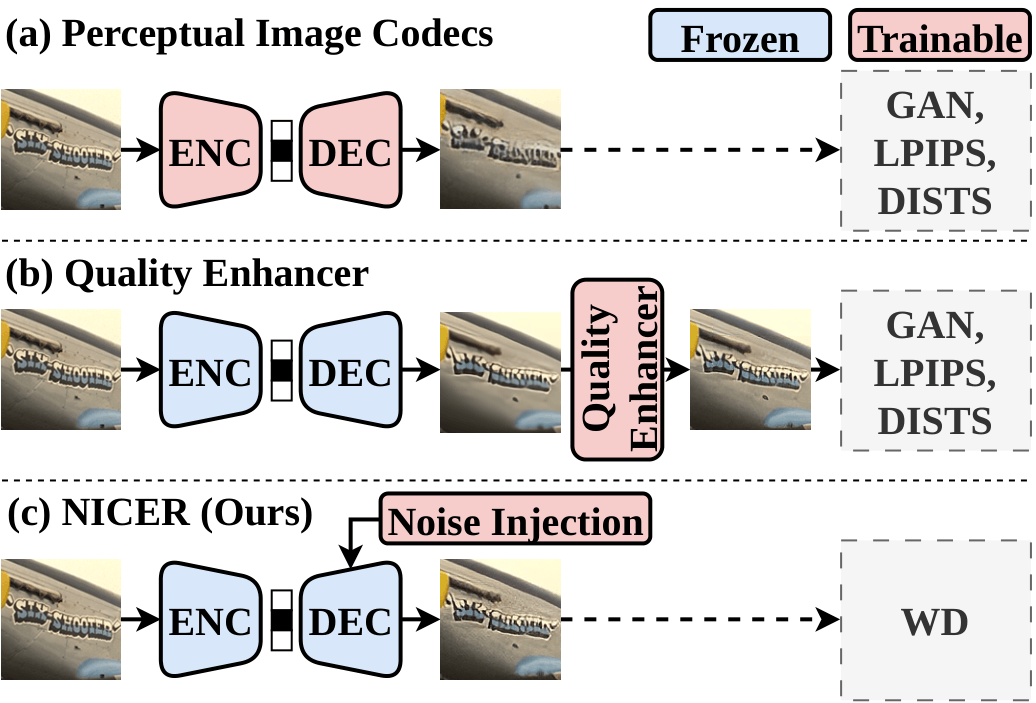}
        \caption{Different approaches for producing perceptually enhanced images.}
        \label{fig:teaser}
    \end{center}
    \vspace{-1.5 em}
\end{figure}

To improve perceptual quality, existing methods can be broadly divided into two categories. \textbf{(i)} The first comprises perceptual image codecs, which integrate generative adversarial networks (GANs) or diffusion models, as illustrated in Fig.~\ref{fig:teaser}(a). These methods are typically trained with adversarial losses or perceptual metrics like LPIPS~\cite{aeic,hific}, and often demand carefully designed training strategies with end-to-end optimization. Their practical deployment, however, is limited by training instability and sensitivity to hyperparameters. 
Diffusion-based methods incur substantial decoding complexity due to iterative denoising and large model sizes, which restrict their applicability in real-time or resource-constrained scenarios, especially for high-resolution images. Moreover, these generative codecs may hallucinate content that diverges from the original image, thereby undermining image fidelity. \textbf{(ii)} The second category encompasses quality enhancement methods, which refine reconstructed images without altering the codec itself, as illustrated in Fig.~\ref{fig:teaser}(b). Conventional enhancement methods typically employ convolutional neural networks~\cite{cnnenhance}, the deterministic nature of which limits their ability to generate visually realistic details. More recently, diffusion-based enhancement methods, such as MoE-DiffIR~\cite{moediffir}, have demonstrated stronger restoration capabilities for compressed images, though at the cost of substantial decoding complexity.

\begin{figure*}[t]
    \centering
    \includegraphics[width=0.85\linewidth]{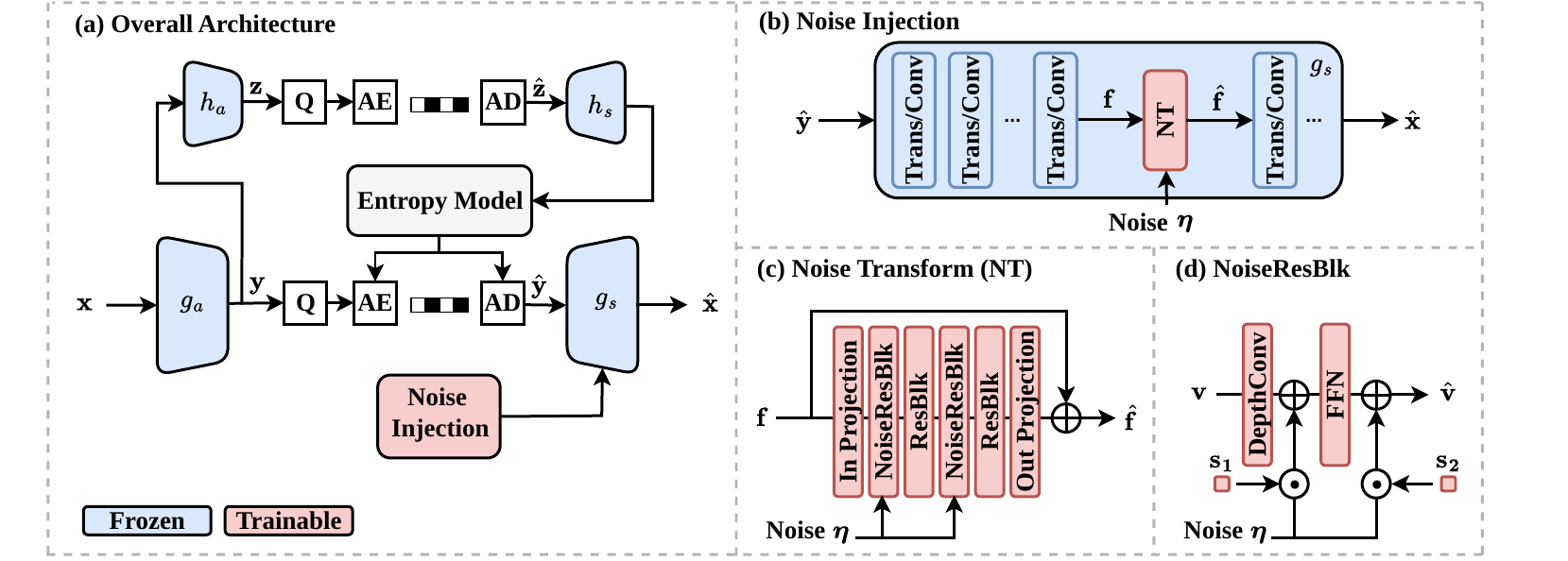}
    \vspace{-1 em}
    \caption{Overall architecture of our proposed method NICER.}
    \label{fig:OverView}
    \vspace{-1.5 em}
\end{figure*}


Motivated by these observations, we explore how randomness can be harnessed to improve reconstructions for human perception without fine-tuning the underlying codec. We propose NICER (\textbf{N}eural \textbf{I}mage \textbf{C}od\textbf{E}cs with \textbf{R}andomness), a framework that adapts decoder features of pretrained NICs through noise perturbations. NICER is trained using the Wasserstein distortion (WD) loss~\cite{wd_loss}, avoiding delicate adversarial training and complex decoders designed for image distribution alignment~\cite{balle2025good}. As depicted in Fig.~\ref{fig:teaser}(c), NICER injects random noise into decoder features to improve perceptual quality. This design preserves the pretrained codec and its reconstruction pipeline, while enabling perceptually improved reconstructions. Our approach differs fundamentally from diffusion-based codecs, where randomness serves as the initial state of an iterative denoising process. Although randomness has recently been explored in an overfitted image codec~\cite{balle2025good}, this setting differs from VAE-based codecs that are trained once and applied to diverse input images. Our main contributions include:

\begin{itemize}
\item We introduce NICER, a framework that leverages random noise to adapt decoder features in pretrained NICs for improved perceptual quality.
\item NICER incorporates Noise Transform as add-on modules that can be applied to existing NICs without retraining them, preserving their original reconstructions while additionally providing perceptually enhanced outputs.
\item Extensive experiments show that NICER consistently improves the perceptual quality of diverse NICs, substantially narrowing the gap to state-of-the-art perceptual image codecs without fine-tuning the base codecs.
\end{itemize}

 %



 %


%


%

\section{Proposed Method}
\label{sec:method}

\subsection{Preliminary}

Most existing NICs adopt a variational autoencoder (VAE) architecture with a hyperprior, comprising a main autoencoder $(g_a, g_s)$, a hyperprior autoencoder $(h_a, h_s)$, and an entropy coder. In Fig.~\ref{fig:OverView}, given an input image $\mathbf{x}\in\mathbb{R}^{3\times H \times W}$, the main encoder $g_a$ transforms $\mathbf{x}$ into a latent representation $\mathbf{y}\in\mathbb{R}^{C_y \times H_y \times W_y}$. The hyperprior encoder $h_a$ then maps $\mathbf{y}$ to a hyper-latent representation $\mathbf{z}\in\mathbb{R}^{C_z \times H_z \times W_z}$. The quantized $\hat{\mathbf{z}}$ is encoded into the bitstream as side information and subsequently decoded to estimate the probability distribution $p(\hat{\mathbf{y}})$ for entropy coding the quantized latents $\hat{\mathbf{y}}$. Finally, $\hat{\mathbf{y}}$ is entropy decoded and passed through the main decoder $g_s$ to reconstruct the image $\hat{\mathbf{x}}$. 

\begin{figure*}[t!]
    \begin{center}
        \centering
        \includegraphics[width=0.9\linewidth]{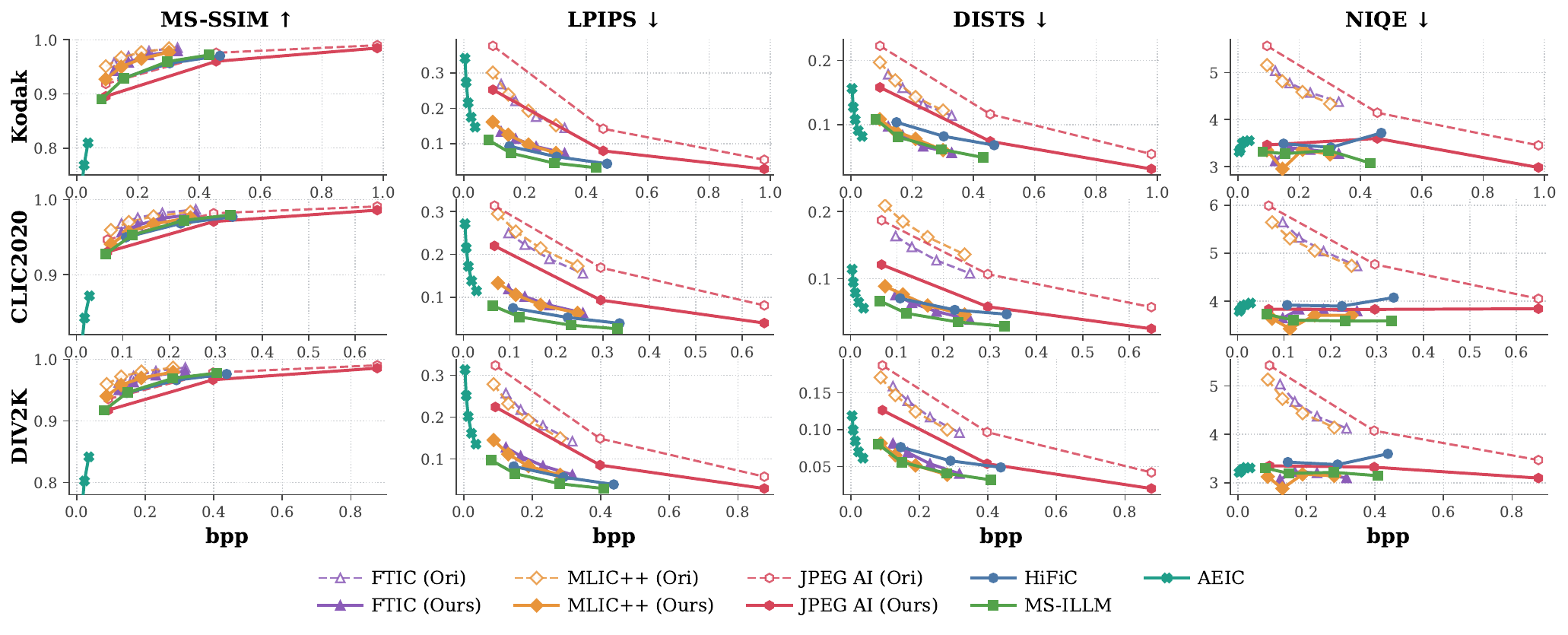}
        \vspace{-1 em}
        \caption{Rate–distortion–perception comparison with state-of-the-art methods on Kodak, CLIC2020, and DIV2K. Solid lines with ``(Ours)" denote base codecs equipped with NICER; dashed lines denote the original codecs. More visualizations are available \href{https://anonymous.4open.science/r/visualization-83D9/README.md}{\textcolor{blue} {\textbf{here}}}.}
        \label{fig:sota_compare}
    \end{center}
    \vspace{-1.5 em}
\end{figure*}


\subsection{System Overview}
Fig.~\ref{fig:OverView}(a) illustrates the overall workflow of NICER. Given a pretrained NIC, NICER improves perceptual quality by adapting the intermediate feature $\mathbf{f}\in\mathbb{R}^{C_f \times H_f\times W_f}$ of the main decoder $g_s$ through noise injection. In our design, the entire pretrained codec remains frozen; only the noise-injection modules are additionally trained. This design preserves the original codec and its rate‑distortion‑optimized reconstructions, while enabling perceptually improved outputs. The noise injection can be activated or deactivated according to user preference.

Fig.~\ref{fig:OverView}(b) shows how NICER employs Noise Transform (NT) modules to inject random noise $\boldsymbol{\eta}\in \mathbb{R}^{1\times H_f \times W_f}\sim \mathcal{N}(0,1)$ into the feature $\mathbf{f}$, producing a refined feature $\hat{\mathbf{f}}$ optimized for perceptual quality. NT modules are inserted after Transformer or convolutional blocks in the decoder. Since features at different layers capture diverse semantic and spatial information, we find that injecting randomness into later decoder blocks is most effective in improving perceptual quality. The noise is applied only to the last two transformer/convolutional blocks.

\subsection{Noise Transform}

Fig.~\ref{fig:OverView}(c) illustrates the design of our NT modules. Given the input features $\mathbf{f}$, the random noise $\boldsymbol{\eta}$ is used to compute residual signals through the Noise Residual Blocks. The resulting residuals are added to the input features to obtain refined features $\hat{\mathbf{f}}$. This design allows the injected noise to synthesize high-frequency details, while the skip connection preserves the original image content in $\mathbf{f}$. The input and output projections are implemented as simple convolutional layers to adjust the channel dimensions of the input features and the residual branch before addition. Our Noise Residual Blocks (Fig.~\ref{fig:OverView}(d)) inject noise $\boldsymbol{\eta}$ at two stages. The first injection is performed after the depthwise convolutional layer to introduce randomness at a coarse feature level, while the second is applied after the feed-forward network (FFN), where the features are further refined. Inspired by~\cite{karras2019style}, we adopt learnable scale factors $\mathbf{s}_1,\mathbf{s}_2\in\mathbb{R}^{C_f \times1\times1}$ to perform channel-wise noise modulation. Specifically, $\boldsymbol{\eta}$ is first broadcast to the shape $C_f \times H_f \times W_f $, multiplied by the corresponding scale factors, and then added to the features at each injection stage. Our design maintains a consistent spatial noise pattern across channels while allowing each channel to adaptively modulate the noise strength.

Unlike the prior work~\cite{balle2025good} that introduces randomness into an overfitted image codec by concatenating random noise with main image latents, our design injects scaled noise directly into feature representations at multiple stages near the final output. For computational efficiency, the residual block, depthwise convolution, and feed-forward network designs follow~\cite{dcvcfm}.

\subsection{Training Objective}

The Noise Transform modules in Fig.~\ref{fig:OverView}(c) are optimized using the Wasserstein distortion (WD) loss introduced in~\cite{wd_loss}. 

\begin{equation}
\mathcal{L}_{\text{WD}}(\mathbf{x}, \mathbf{\hat{x}}) = \sum w(\sigma) \cdot W_2\big(s(\mathbf{x}), s(\mathbf{\hat{x}})\big)
\end{equation}
where $W_2(\cdot,\cdot)$ is the 2-Wasserstein divergence between the local Gaussian distributions $s(\mathbf{x})$ and $s(\mathbf{\hat{x}})$, computed from the VGG features of the original image $\mathbf{x}$ and the decoded image $\mathbf{\hat{x}}$, and $w(\sigma)$ is a weight determined by the scale $\sigma$, which we fix to $\sigma=32$ in our training. Compared with MSE, MS-SSIM, and full-reference perceptual losses such as LPIPS~\cite{lpips} and DISTS~\cite{dists}, WD relaxes strict point-wise matching by encouraging local patches of the reconstructed image to share similar statistics with those of the original image. This allows reconstructed textures to deviate from the exact ground truth while remaining perceptually plausible and aligned with human perception. For JPEG-AI~\cite{jpegai}, reconstructed YUV images are converted into RGB before computing the WD loss.


\section{Experimental Results}
\label{sec:results}
\begin{figure}[t!]
    \begin{center}
        \centering
        \includegraphics[width=0.9\linewidth]{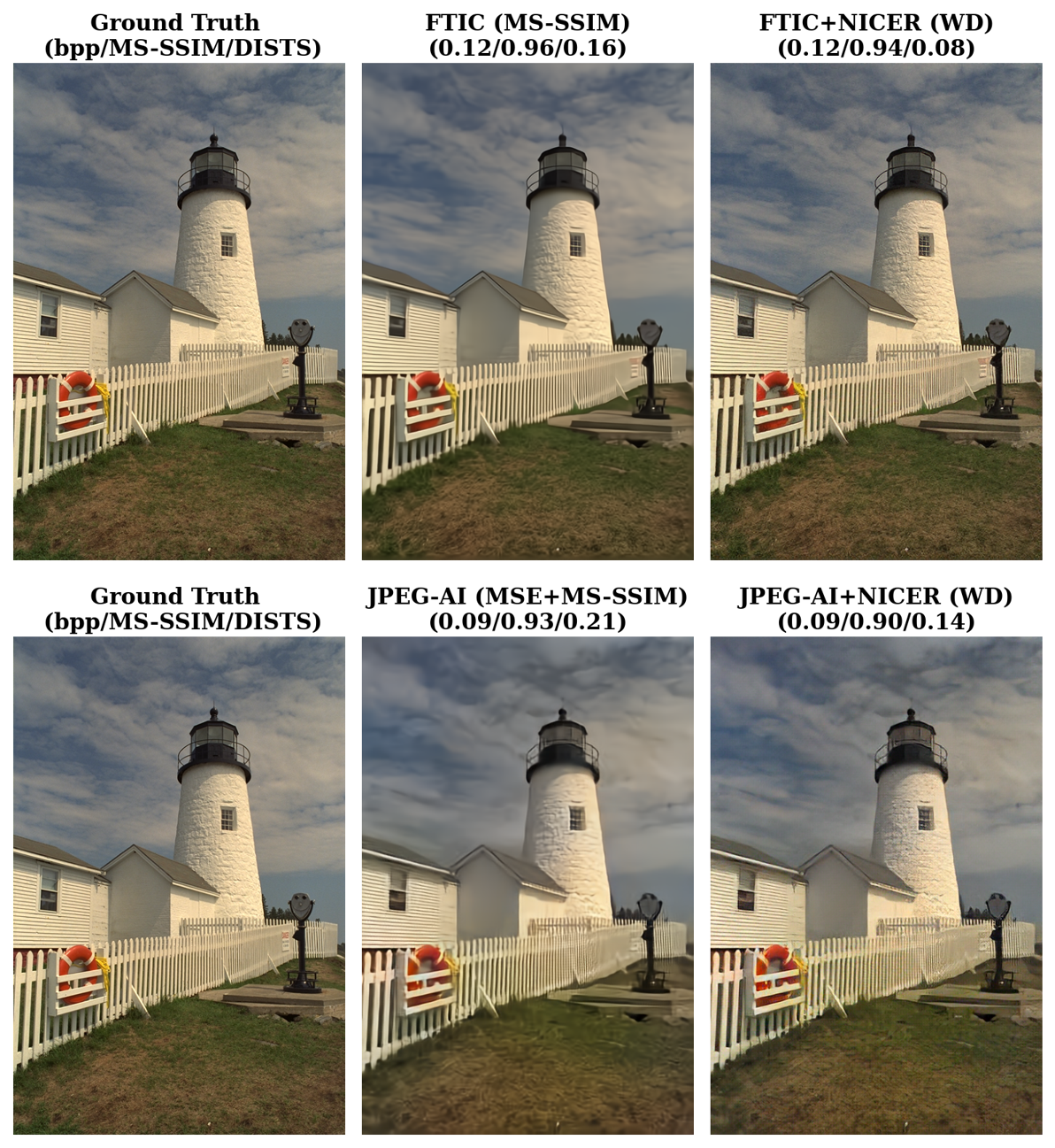}
        \vspace{-1 em}
        \caption{Visualization of reconstructions. Additional qualitative comparisons are available \href{https://anonymous.4open.science/r/visualization-83D9/README.md}{\textcolor{blue}{\textbf{here}}}.}
        \label{fig:sota_visualization}
    \end{center}
    \vspace{-1.5 em}
\end{figure}


\subsection{Settings}
To benchmark our approach against competing methods, we adopt widely used evaluation criteria, including MS-SSIM~\cite{ssim}, DISTS~\cite{dists}, and LPIPS~\cite{lpips} as full-reference metrics, along with NIQE~\cite{niqe} for no-reference quality assessment. For perceptual compression, we compare against state-of-the-art baselines, including AEIC~\cite{aeic}, MS-ILLM~\cite{msillm}, and HiFiC~\cite{hific}, and further consider MoE-DiffIR~\cite{moediffir} as a representative enhancement framework. Following a common evaluation protocol, we train on MLIC-Train-100k~\cite{mlicpp} and evaluate on Kodak~\cite{kodak}, the DIV2K~\cite{div2k} validation set, and the CLIC2020~\cite{clic2020} test set.  We employ FTIC ~\cite{ftic} as a Transformer-based base codec, while MLIC++~\cite{mlicpp} and JPEG-AI~\cite{jpegai} serve as CNN-based counterparts. We use the MS-SSIM variants of FTIC and MLIC++, while JPEG-AI is optimized for both MSE and MS-SSIM. All base codecs remain frozen.

\subsection{Comparison with State-of-the-Art Perceptual Image Codecs}
Fig.~\ref{fig:sota_compare} presents the rate-distortion performance under different evaluation metrics. We make the following observations. First, NICER consistently improves perceptual quality of the base codecs, as evidenced by gains in DISTS, LPIPS, and NIQE across all three datasets. Meanwhile, MS-SSIM remains high, indicating that perceptual improvements do not substantially compromise image fidelity. Second, when equipped with the proposed modules, the base codecs originally optimized for fidelity metrics such as MS-SSIM can achieve DISTS performance comparable to state-of-the-art perceptual image codecs. Although AEIC is highly optimized for perceptual quality at extremely low bit rates, this setting is not the primary focus of our work, as we aim to improve the perceptual quality of existing pretrained NICs. Moreover, AEIC suffers from a substantial drop in MS-SSIM, indicating reduced reconstruction fidelity. Fig.~\ref{fig:sota_visualization} compares the original and perceptually enhanced reconstructions. The Noise Transform modules effectively enhance high-frequency regions that appear blurry in the original reconstructions, improving perceptual quality over the base codec, as indicated by the lower DISTS score.



\subsection{Comparison with Quality Enhancement Framework}

Table~\ref{tab:compare_enhance} compares NICER with MoE-DiffIR, a quality enhancement framework for compressed images. \textcolor{black}{NICER provides comparable or slightly better perceptual quality, yielding lower LPIPS, DISTS, and NIQE scores.} This suggests that adapting codec features toward perceptual quality is more effective than directly enhancing reconstructed images in the pixel domain, as commonly adopted by quality enhancement methods. Moreover, MoE-DiffIR introduces substantial complexity overhead in terms of multiply-accumulate operations (MAC) per pixel. This further indicates that pixel-domain quality enhancement is computationally more expensive than our feature-level adaptation approach.



\subsection{Effectiveness of Randomness}
\begin{figure}[t!]
    \begin{center}
        \centering
        \includegraphics[width=0.9\linewidth]{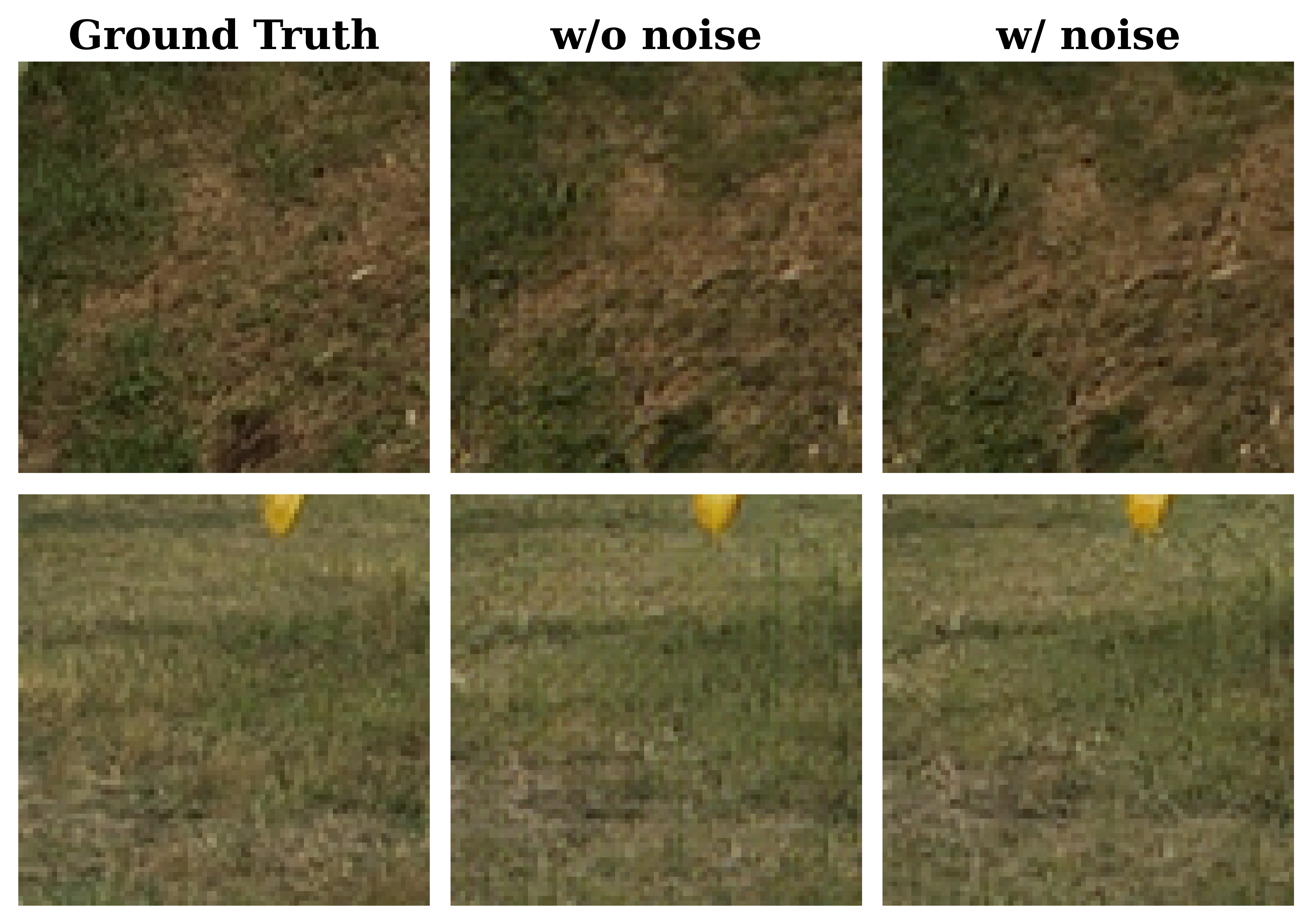}
        \vspace{-1 em}
        \caption{Cropped reconstructions with and without random noise. More visualizations are available \href{https://anonymous.4open.science/r/visualization-83D9/README.md}{\textcolor{blue}{\textbf{here}}}.} 
        \label{fig:noise_2}
    \end{center}
    \vspace{-1.5 em}
\end{figure}



\begin{table}[t]
\centering
\caption{Comparison with MoE-DiffIR. Additional qualitative comparisons are available \href{https://anonymous.4open.science/r/visualization-83D9/README.md}{\textcolor{blue}{\textbf{here}}}.}
\label{tab:compare_enhance}
\setlength{\tabcolsep}{1.5pt}
\footnotesize
\begin{tabular}{c|l|cccc|c}
\hline
\textbf{bpp}          & \multicolumn{1}{c|}{\textbf{Methods}} & \textbf{MS-SSIM}$\uparrow$ & \textbf{LPIPS}$\downarrow$ & \textbf{DISTS}$\downarrow$ & \textbf{NIQE}$\downarrow$ & \textbf{$\Delta$MMAC/px} \\ \hline
\multirow{3}{*}{0.13} & FTIC (baseline)                       & \textbf{0.96}                               & 0.27                                        & 0.18                                        & 5.04                                       & -                        \\ \cline{2-7} 
                      & + MoE-DiffIR                          & 0.94                                        & 0.15                                        & 0.10                                        & 3.60                                       & 641                      \\
                      & + NICER (Ours)                        & 0.94                                        & \textbf{0.14}                               & \textbf{0.09}                               & \textbf{3.13}                              & \textbf{0.14}            \\ \hhline{=======}
\multirow{3}{*}{0.17} & FTIC (baseline)                       & \textbf{0.97}                               & 0.22                                        & 0.16                                        & 4.78                                       & -                        \\ \cline{2-7} 
                      & + MoE-DiffIR                          & 0.96                                        & 0.13                                        & 0.09                                        & 3.57                                       & 641                      \\
                      & + NICER (Ours)                        & 0.96                                        & \textbf{0.12}                               & \textbf{0.08}                               & \textbf{3.37}                              & \textbf{0.14}            \\ \hline
\end{tabular}
\vspace{-1.5 em}
\end{table}


\begin{table}[]

\end{table}
To assess the contribution of random noise in our approach, we disable the noise input in the NT modules by replacing it with a constant zero input and subsequently finetuning the modules. This modification converts the stochastic decoder into a deterministic one by removing the randomness source.

Fig.~\ref{fig:noise_2} compares the reconstructed images produced with and without random noise. The results show randomness enables the decoder to synthesize high-frequency textures, whereas such textures look artificial when the noise source is absent.

\begin{figure}[t!]
    \begin{center}
        \centering
        \includegraphics[width=0.85\linewidth]{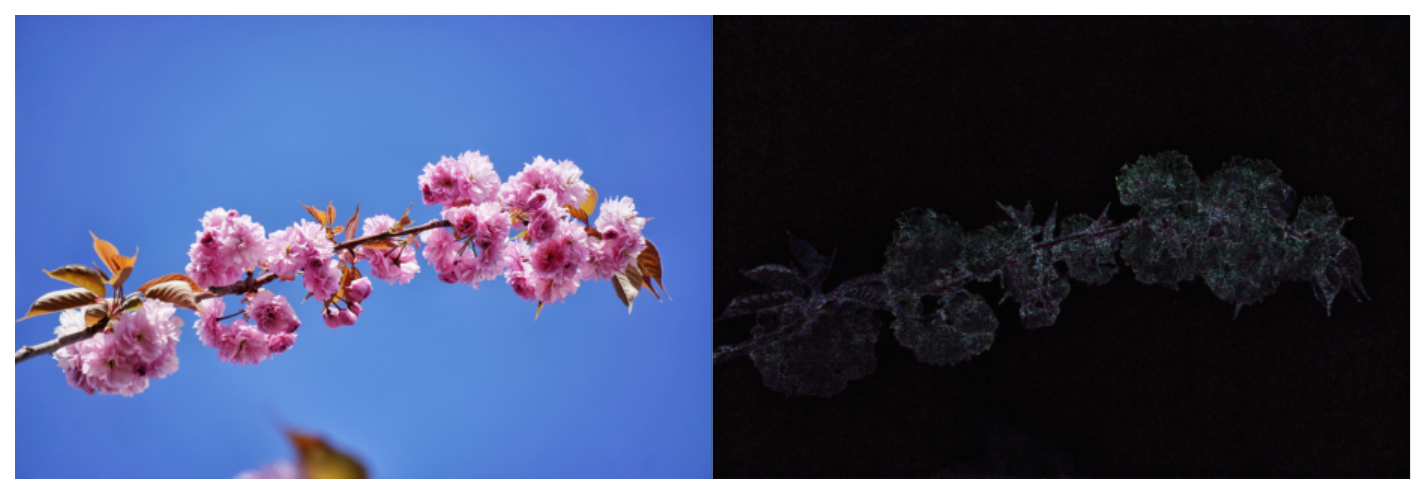}
        \vspace{-1 em}
        \caption{ Noise map of DIV2K 0898, obtained by subtracting two reconstructions of the same compressed image decoded with two different random seeds (amplified 5×).}
        \label{fig:noise_map}
    \end{center}
    \vspace{-1.5 em}
\end{figure}

Fig.~\ref{fig:noise_map} further illustrates how randomness works in our approach. Specifically, we measure the difference between two reconstructed images generated using different random seeds. The results show that the differences mainly appear in high-frequency regions, while the background remains largely unchanged. This indicates that our Noise Transform modules primarily synthesize high-frequency details while preserving consistent low-frequency content.


\subsection{Noise Injection}




\begin{table}[t]
\centering
\caption{Ablation on the noise injection position on Kodak at 0.12 bpp. Complexity is reported only for the Noise Transform modules.}
\label{tab:noise_position}
\setlength{\tabcolsep}{3pt}
\footnotesize
\begin{tabular}{l|cccc|c}
\hline
\textbf{Position} & \textbf{MS-SSIM}$\uparrow$ & \textbf{LPIPS}$\downarrow$ & \textbf{DISTS}$\downarrow$ & \textbf{NIQE}$\downarrow$ & \textbf{MMAC/px}\\ \hline
(A) Main Latents   & \textbf{0.94}& 0.15& 0.11& 4.53&        0.13\\
(B) Dec. Output  & 0.93& 0.18& 0.13& 3.89&         0.13\\
(C) Every Block   & \textbf{0.94}& \textbf{0.13}& \textbf{0.09}& 3.49&        0.14\\
(D) Ours          & \textbf{0.94} & 0.14          & \textbf{0.09} & \textbf{3.13}  & 0.14\\ \hline
\end{tabular}
\vspace{-1.5 em}
\end{table}
 We investigate several alternative ways of injecting noise into pretrained NICs, including (A) applying NT to the main latents $\hat{\mathbf{y}}$; (B) applying NT to the decoder output, where the NT input is the reconstructed image $\hat{\mathbf{x}}$; (C) applying NT to every Transformer/Convolutional block of the pretrained NIC; and (D) our current implementation. Table~\ref{tab:noise_position} shows (D) achieves comparable MS-SSIM, LPIPS, and DISTS to (C), while substantially improving NIQE. It also considerably outperforms (A) and (B) on perceptual metrics. 
 

\section{Conclusion}
\label{sec:conclusion}
This work presents NICER, a plug-in framework that enhances perceptual reconstructions across diverse neural image codecs by leveraging randomness to adapt pretrained decoder features. NICER injected noise into the image decoder through Noise Transform modules, facilitating the synthesis of high-frequency details. Extensive experiments show that NICER consistently improves the perceptual quality of various NICs.

\section*{Acknowledgment}
This work is supported by MediaTek Advanced Research Center, Wistron Corporation and National Science and Technology Council (NSTC), Taiwan, under Grants 113-2634-F-A49-007-, 112-2221-E-A49-092-MY3, and 114-2221-E-A49-035-MY3. We thank to National Center  for High-performance Computing (NCHC) and Wistron Corporation for providing computational and storage resources.

\bibliographystyle{IEEEtran}
\bibliography{refs}

\end{document}